\documentclass[aps,prc,reprint,nofootinbib,floatfix]{revtex4-2}
\usepackage{float}

\usepackage{graphicx}
\usepackage{dcolumn}
\usepackage{bm}
\usepackage{amsmath}

\usepackage{orcidlink} 
\usepackage{booktabs}
\usepackage{braket}
\usepackage{float}
\usepackage{multirow}

\begin{document}

\title{Large-scale fission properties with BSkG3 II: fission fragment distributions}

\author{A. Sánchez-Fernández$^{1,2}$}
\author{D. Regnier$^{3,4}$}
\author{W. Ryssens$^{1,2}$}
\author{S. Goriely$^{1,2}$}

\affiliation{$^1$Institut d'Astronomie et d'Astrophysique, Université Libre de Bruxelles, Brussels, Belgium} 
\affiliation{$^2$Brussels Laboratory of the Universe - BLU-ULB, Brussels, Belgium} 
\affiliation{$^3$CEA, DAM, DIF, 91297 Arpajon, France} 
\affiliation{$^4$ Université Paris-Saclay, CEA, Laboratoire Matière en Conditions Extrêmes, 91680 Bruyères-le-Châtel, France}

\date{\today}

\begin{abstract}
We present a large-scale dataset of fission fragment distributions calculated within a unified framework based on the BSkG3 energy density functional (EDF) and the time-dependent generator coordinate method (TDGCM). Building on the demonstrated performance of BSkG3 in describing nuclear ground state properties, empirical fission barriers, and spontaneous fission half-lives, we generated more than one thousand axially symmetric potential energy surfaces (PESs), from ground state to scission, covering the region $90\leq Z\leq110$. Fission yields were subsequently calculated on these PESs using the TDGCM code FELIX. To extend the dataset from pre-neutron-emission to post-neutron-emission yields, we extracted fission fragment properties directly from scission configurations and used them to model prompt neutron emission. The results show good agreement with available experimental data for both spontaneous and neutron-induced fission yields, as well as for prompt neutron multiplicities. This combination of broad nuclear coverage, a unified theoretical framework, and post-neutron-emission predictions makes the dataset particularly well suited for applications in nuclear astrophysics, including $r-$process nucleosynthesis simulations.

\end{abstract}

\maketitle

\section{Introduction}

Fission fragment distributions (FFDs) are a cornerstone of the quantitative description of nuclear fission, as they determine the mass, charge, kinetic energy, and excitation energy of the fragments produced in the scission process. These distributions directly govern the emission of prompt and delayed neutrons and $\gamma$-rays, the decay heat released by fission products, and the build-up of isotopic inventories. As a result, accurate FFDs are essential for a broad range of applications, including nuclear reactor design and safety analysis, spent-fuel characterization, criticality calculations \cite{Plompen2012}, nuclear data evaluations \cite{IAEA2000,Vogt2026}, safeguards and non-proliferation \cite{Mayer2013}, nuclear medicine \cite{Li2026} as well as nucleosynthesis \cite{Goriely15} studies and the interpretation of experimental observables. The predictive modeling of FFDs therefore remains one of the central challenges in fission theory and a key requirement for reliable simulations across both fundamental and applied nuclear science.

Most of the applications require a level of accuracy that only highly phenomenological models calibrated on experimental data can reliably provide. At the most phenomenological end of the modelling spectrum, the Wahl model~\cite{Wahl1988} represents fission yields as a superposition of Gaussian functions, whose parameters are adjusted on a case-by-case basis to reproduce their dependence on fragment masses and charges. In a similar spirit, the Cascading Gamma-ray Multiplicity and Fission (CGMF) code~\cite{Talou2011} describes fission observables by parameterizing Gaussian distributions in terms of compound nucleus properties, such as its mass, charge, and excitation energy. Further along the spectrum, the GEF (General Description of Fission
Observables) code~\cite{Schmidt2016} combines a physically motivated description of the main fission channels with a global adjustment to empirical systematics, providing semi-empirical estimates of fission observables across a broad range of nuclei and excitation
energies~\cite{Schmitt2018}. While these models achieve remarkable agreement for well-known fissioning nuclei, they remain fundamentally limited by parametrizations calibrated within or near the experimentally accessible regions of the nuclear chart. Consequently, their predictive power decreases significantly when extrapolated to nuclei far from stability. This limitation is particularly important in nuclear astrophysics. The rapid neutron-capture process~\cite{Arnould07,arnould2020,Cowan21}, or $r-$process, involves extremely neutron-rich nuclei that lie far beyond the reach of current experiments. Reliable predictions of fission fragment yields for these nuclei are essential for describing the recycling of material through fission, while accurate fission rates are needed to determine the termination and late-time evolution of the $r-$process~\cite{Goriely15b}. Consequently, a predictive framework capable of providing fission observables across experimentally inaccessible regions of the nuclear chart is crucial for robust $r-$process simulations. 

For such exotic nuclei, microscopic models, namely theoretical frameworks rooted in quantum many-body physics, offer a more reliable alternative to phenomenological or empirical approaches. They  provide a physically motivated description of fission and a more robust basis for extrapolation into experimentally unexplored regions. However, even within microscopic approaches, the description of FFDs can take different forms. On the one hand, scission-point models, such as SPY~\cite{Lemaitre2019}, focus exclusively on the properties of the nascent fission fragments at scission, where the two fragments are assumed to be formed in close proximity, and their statistical population determines the resulting FFDs. Despite the good level of agreement achieved in many cases, scission-point models rely on a number of simplifying assumptions that limit their predictive power. In particular, they neglect the dynamical evolution from saddle to scission, reducing the problem to a static description of the system at scission. Moreover, their results depend sensitively on the chosen scission criterion, which introduces an inherent model ambiguity.

On the other hand, energy density functional (EDF) models provide a unified framework for describing both the compound nucleus and its evolution towards fission. In particular, fully time-dependent EDF approaches can, in principle, describe the fission process while retaining the microscopic degrees of freedom throughout the evolution, thereby accounting for non-adiabatic effects, intrinsic excitation, and one-body dissipation in a self-consistent manner. However, a single time-dependent EDF trajectory lacks the large shape fluctuations necessary to predict fission yields \cite{Scamps15}. In addition, the high computational cost associated with the generation of many trajectories currently limits its application to a relatively small number of selected case studies~\cite{Li2024,Bulgac2025,Bjelcic2026}. A more tractable alternative is to reduce the problem to a finite-dimensional collective space spanned by a set of deformation parameters characterizing the nuclear shape. Constrained self-consistent calculations can then be used to determine the potential energy surface (PES) as a function of the chosen collective coordinates, together with the associated collective inertia tensor. Such EDF-based calculations have been shown to accurately reproduce key properties of the fission landscape, including fission barrier properties and spontaneous fission (SF) half-lives~\cite{Schunck16,Giuliani13,Rodriguez14,Rodriguez20,Grams23,Sanchez2026}.

Within this collective-space framework, an additional dynamical treatment is required to determine the evolution of the system towards scission and, ultimately, the resulting FFDs. The construction of the PES and collective inertias is typically performed by minimizing the energy of the system for a series of pre-defined nuclear deformations.
These microscopic inputs provide the basis for several dynamical approaches, including stochastic methods based on Langevin equations~\cite{Abe1986,Usang2019}, which incorporate dissipation and fluctuations through friction and diffusion tensors; methods that sample tunneling probabilities to different pre-fragment configurations~\cite{Sadhukhan2020}; and time-dependent generator coordinate method (TDGCM) calculations, in which a collective wave packet evolves across the PES until it reaches a scission frontier defined by a set of scission configurations~\cite{Goutte2005}. These approaches have been shown to reproduce experimental mass and charge yields, their dependence on the excitation energy of the compound nucleus, and transitions between asymmetric and symmetric fission modes. However, none of these EDF-based approaches has, to date, been applied at the scale required for systematic predictions across broad regions of the nuclear chart or routinely extended to post-neutron-emission yields, which additionally require an accurate description of the properties of the fission fragments. The most recent EDF-based study to address prompt neutron multiplicities dates back to 2007 and was limited to a few isotopes of Th and Fm~\cite{Dubray2007}.

Building upon our previous work \cite{Sanchez2026b}, we exploit the PESs obtained within the BSkG3 EDF framework \cite{Grams23} to produce a set of pre- and post-neutron emission FFDs consistent with the description of ground state (GS) properties, fission barriers, and SF half-lives \cite{Sanchez2026b}. In doing so, we aim to provide the most comprehensive set of fission properties for astrophysical applications derived from an EDF-based framework, building upon a microscopic model that has already demonstrated state-of-the-art accuracy in reproducing experimental masses, radii \cite{Grams23}, fission barriers and SF half-lives\cite{Sanchez2026,Sanchez2026b}. We demonstrate that TDGCM calculations performed with the FELIX code~\cite{Regnier2018} on BSkG3 PESs, combined with fragment properties at scission extracted directly from the PESs, reproduce mass and charge yield distributions, as well as prompt neutron multiplicities, in good agreement with experimental data from both spontaneous and neutron-induced fission. Furthermore, our methodology requires fitting only the parameters of two Gaussian functions and a phenomenological term that accounts for even–odd staggering in the fragment charge distributions, using a limited set of experimental pre-neutron-emission data for calibration. Owing to its minimal phenomenological input and consistency with the description of other GS and fission observables, the approach is particularly well suited for large-scale applications aimed at generating datasets of FFDs and prompt neutron multiplicities for $r-$process nucleosynthesis simulations. We show that predictions for the heaviest and most exotic nuclei in the region relevant to the $r-$process differ substantially from those obtained with scission-point models, which neglect the dynamical evolution from saddle to scission.

The paper is organized as follows. In Sect.~\ref{theor}, we present the theoretical framework, including the combination of the BSkG3 model with TDGCM calculations\footnote{Throughout this work, BSkG3+TDGCM refers to the combined approach in which PESs, collective inertias and scission configurations are obtained from the BSkG3 EDF and fission fragment yields are calculated using TDGCM as implemented in FELIX. For brevity, we occasionally use BSkG3 as shorthand for this approach, particularly in figures and tables, where space is limited.}, as well as the treatment adopted for prompt neutron emission. In Sect.~\ref{tests}, we investigate the sensitivity of the predicted FFDs  to the definition of the scission configurations and to the excitation-energy regime of the reaction. Section~\ref{compar} presents a comparison between our pre- and post-neutron emission FFDs and available experimental data for both neutron-induced and SF. In Sect.~\ref{large_scale_section} we present an overview of the full dataset of fission yields suitable for $r-$process simulations, including a comparison with previous studies based on SPY and the semiempirical predictions from GEF. Finally, Sect.~\ref{conclu} summarizes the main results of this work and discusses future perspectives.

\section{Theoretical framework}\label{theor}

\subsection{Potential energy surfaces and collective inertias}

The methodology relies on two main ingredients: the PES and the collective inertia tensor, both computed using the BSkG3 EDF. We solve the constrained HFB equations on a three-dimensional coordinate-space mesh using the nuclear structure code MOCCa \cite{RyssensThesis}. 

The collective inertia tensors are derived within the adiabatic time-dependent Hartree-Fock-Bogoliubov (ATDHFB) formalism in the cranking approximation \cite{Baran2011,Giuliani18}. As in most EDF-based descriptions of FFDs, the collective space is parameterized in terms of the axial quadrupole, $Q_{20}$, and octupole, $Q_{30}$, mass moments \cite{Schunck16}, defined as
\begin{equation}
Q_{lm} =\int d^3r\, \rho(\mathbf{r})\, r^l Y_{lm}(\theta, \phi),
\end{equation}
where $\rho(\mathbf{r})$ is the nuclear matter density and $Y_{lm}(\theta, \phi)$ denotes the spherical harmonic of degree $l$ and order $m$. The quadrupole moment controls the elongation of the compound nucleus, while the octupole moment encodes the mass asymmetry between the emerging fragments. 

We construct our PESs covering a wide range in both quadrupole and octupole deformation to ensure that the compound nucleus reaches post-scission configurations and that the fragment mass range is sufficiently broad to yield realistic FFDs. In the case of the heaviest nuclei this means reaching configurations with $Q_{20}$ ($Q_{30}$) beyond 300 b (200 b$^{3/2}$). Although it is well established that the inclusion of triaxial degrees of freedom can lower fission barrier heights up to a few MeV~\cite{Ryssens15b,Sanchez2026b}, we restrict the present study to axially symmetric configurations. To this end, we impose the additional constraints $Q_{22} = Q_{32} = 0$. For configurations with
$Q_{30}=0$ we impose reflection symmetry with respect to the $z=0$ plane,
while for those with $Q_{30}>0$ a constraint on $Q_{10}=0$ is included. Throughout the calculations, we preserve $z$-signature and $y$-time-simplex symmetries, allowing us to restrict the computation of the single-particle wave functions to the region $x,y>0$. The wave functions in the remaining spatial domain are reconstructed using the corresponding symmetry transformations. In addition, time-reversal symmetry is preserved for both even- and odd-mass nuclei, the latter being treated within the equal-filling approximation~\cite{Robledo08}\footnote{Strict time-reversal symmetry forces all time-odd densities and fields to vanish. For the static potential-energy surfaces considered here, this is well justified: it was shown in
Ref.~\cite{Ryssens23} that lifting time-reversal symmetry leaves the BSkG-based PESs essentially unchanged. The situation is less clear for the collective inertias, since time-odd fields are known to contribute to them~\cite{Sun2025}. The impact of time-odd fields on the ATDHFB inertias employed in this work has not been studied, and
their consequences for the GCM formalism itself remain unknown~\cite{Bender20}.}.

Since the numerical setup of MOCCa is identical to that used in our previous publications, we refer the reader to \cite{Sanchez2026b} for further details. Nonetheless, for each nucleus we performed about 10$^3$ HFB calculations in which the simulation box size and grid spacing were optimized to accommodate all relevant nuclear shapes, ranging from compact configurations near the GS to strongly elongated configurations corresponding to two separated fragments, without compromising numerical accuracy. In addition, the number of single-particle wave functions was chosen to ensure convergence of the components of the inertia tensor. 
Within the TDGCM framework, the nuclear many-body wave function is expressed through the ansatz
\begin{equation}
    \ket{\Psi(t)}=\int d\boldsymbol{q}\, f(\boldsymbol{q},t)\ket{\Psi(\boldsymbol{q})},
\end{equation}
where, in the present work, $\boldsymbol{q}\equiv(Q_{20},Q_{30})$, and $\ket{\Psi(\boldsymbol{q})}$ denotes the constrained HFB states associated with the collective coordinates $(Q_{20},Q_{30})$. The coefficients $f(\boldsymbol{q},t)$ are obtained by solving the Hill--Wheeler equation within the Gaussian overlap approximation, in which the norm overlaps are approximated by Gaussian form factors. This leads to the following Schrödinger-like collective equation:
\begin{equation}
    i\hbar\frac{\partial}{\partial t}g(\boldsymbol{q},t)
    =
    \left[
    -\frac{\hbar^2}{2}
    \sum_{kl}
    \frac{\partial}{\partial q_k}
    B_{kl}(\boldsymbol{q})
    \frac{\partial}{\partial q_l}
    +V(\boldsymbol{q})
    \right]
    g(\boldsymbol{q},t),
\end{equation}
where the coefficients $g(\boldsymbol{q},t)$ are related to $f(\boldsymbol{q},t)$, $B_{kl}(\boldsymbol{q})$ denotes the microscopic inertia tensor and $V(\boldsymbol{q})$ corresponds to the HFB energy defining the PES. Consistent with our previous work, we set the zero-point energy (ZPE) term to zero. This is based on (i) the inclusion in the BSkG3 model of vibrational and rotational corrections fitted to the RIPL-3 empirical fission barriers~\cite{capote2009}, and (ii) the good agreement obtained for SF half-lives when this term is set to zero, indicating that these corrections already account for the bulk of the quantal fluctuations along the fission path, so that adding a further ZPE correction on top of them would amount to double counting.

Once the collective wave function $g(\boldsymbol{q},t)$ is determined, the probability current can be evaluated at each point in collective space and time:
\begin{equation}
    \boldsymbol{J}(\boldsymbol{q},t)
    =
    \frac{\hbar}{2i}
    B(\boldsymbol{q})
    \left[
    g^*(\boldsymbol{q},t)\nabla g(\boldsymbol{q},t)
    -
    g(\boldsymbol{q},t)\nabla g^*(\boldsymbol{q},t)
    \right].
\end{equation}

The probability current is subsequently used to compute the integrated probability flux through the frontier $\xi$ of the simulation domain, which approximately represents scission configurations immediately preceding the sudden separation of the pre-fragments:
\begin{equation}
 F(\xi,t)=
 \int_{0}^{t} dT
 \int_{\boldsymbol{q}\in\xi}
 \boldsymbol{J}(\boldsymbol{q},T)\cdot d\boldsymbol{S}.
\end{equation}

To define the boundary of the simulation domain and extract fragment properties at scission, we employ the expectation value of the neck operator
\begin{equation}
\hat{q}_{\rm neck}
=
\exp\left[
-\frac{(z-z_0)^2}{a_0^2}
\right],
\end{equation}
where $a_0 = 1$ fm and $z_0$ denotes the neck position, defined as the location of the density minimum between the two maxima associated with the centers of mass of the pre-fragments. Since abrupt energy discontinuities associated with scission occur at low-neck configurations, typically characterized by $\braket{\hat{q}_{\rm neck}} < 6$, the boundary of the simulation domain is defined by the condition $\braket{\hat{q}_{\rm neck}} = 6$. This criterion, however, is not universal and must be assessed on a case-by-case basis through visual inspection. The goal is to strike a balance between approaching scission as closely as possible, encompassing a sufficiently broad range of potential fragmentation mechanisms, and minimizing the number of configurations affected by discontinuities.

Finally, the raw fission yields are obtained from the asymptotic integrated flux according to
\begin{equation}
    Y_{\rm raw}(Z,A)\propto
    \sum_{\xi\in(Z,A)}
    \lim_{t\rightarrow\infty}
    F(\xi,t),
\end{equation}
where the charge and mass numbers of the fragments associated with each frontier element are determined by integrating the proton and nucleon densities on the left and right sides of the neck position~\cite{Verriere2019}, respectively:

\begin{equation}
\begin{pmatrix}
Z_{\rm left} \\[4pt]
A_{\rm left} \\[4pt]
\end{pmatrix}
=
\int_{-\infty}^{z_0} dz
\int_{-\infty}^{\infty} dy
\int_{-\infty}^{\infty} dx
\begin{pmatrix}
\rho_p(x,y,z) \\[4pt]
\rho(x,y,z) \\[4pt]
\end{pmatrix}
\end{equation}
while the corresponding right fragment is defined by integrating over the region $z_0 \le z < \infty$. The same procedure is also applied to determine the quadrupole moment of each fragment.

To initialize the simulation, a collective wave packet is constructed in the GS well by performing a quadratic expansion of the potential energy surface around the GS. The initial excitation energy of the wave packet is chosen according to the reaction mechanism under consideration. For more details on the TDGCM formalism and its numerical implementation in FELIX, we refer the reader to the original works~\cite{Regnier2016,Regnier2018}.

Integrating the flux probability across the frontier yields the raw pre-neutron-emission FFD. However, these results cannot be directly compared with experimental data for several reasons. First, experimental setups are subject to finite mass resolution. Second, due to the finite neck size used to define the scission configuration, approximately six particles can be randomly distributed between the two fragments at scission. Third, the HFB equations constrain the particle number of the compound nucleus only on average. Consequently, the pre-fragments generally have non-integer proton and neutron numbers. To account for these particle-number fluctuations, we convolute the calculated yields with Gaussian kernels, following the approach of \cite{Lemaitre2019}:
\begin{equation}
\begin{aligned}\label{eq:smooth_gaus}
&Y_{\mathrm{smooth}}(Z,A)= {}\\
&\sum_{i=-w_Z}^{w_Z} \sum_{j=-w_A}^{w_A} Y_{\mathrm{raw}}(Z+i, A+j)\, C_Z \, C_A e^{-\left(\frac{i^2}{2\sigma_Z^2}+\frac{j^2}{2\sigma_A^2}\right)} \, .
\end{aligned}
\end{equation}
where the summation ranges $w_Z$ and $w_A$, as well as the widths $\sigma_Z$ and $\sigma_A$, are globally adjusted to reproduce the pre-neutron mass and charge yields from thermal neutron-induced fission experiments in a representative set of actinides. 

In addition, to preserve the odd-even staggering in the charge distributions, the pre-neutron fragment mass and charge yields ($Y_{\rm pre}$) are obtained by introducing the phenomenological correction \cite{Vinas2024}
\begin{equation}\label{eq:oe_stag}
Y_{\rm pre}(Z,A) = Y_{\mathrm{smooth}}(Z,A)\left[1 + \delta_{\mathrm{oe}}(-1)^Z \right],
\end{equation}
where $\delta_{\mathrm{oe}}$ is treated as a free parameter adjusted to experimental data. The optimal parameter set found corresponds to $w_Z = 3$, $w_A = 9$, $\sigma_Z = 1.8$, $\sigma_A = 5.2$\footnote{We note that the fitted value $\sigma_A \simeq 5.2$ is of the same
order as the average number of nucleons in the neck. The two
quantities are not expected to coincide, however: the smoothing is
an effective broadening that also absorbs the intrinsic
particle-number fluctuations of the pre-fragments as well as
dynamical effects beyond the static PES description, in addition to
the partitioning of the neck nucleons.}, and $\delta_{\mathrm{oe}} = 0.19$.

While we acknowledge that beyond-mean-field techniques, such as particle-number restoration, can be employed to improve the description of pre-neutron emission yields, their application in large-scale calculations remains computationally prohibitive. Such approaches require not only projection calculations, but also a significantly larger number of scission configurations, i.e., a denser sampling of points on each fission PES~\cite{Verriere2021}.

\subsection{Neutron evaporation and post-neutron emission FFDs}

While pre-neutron emission FFDs provide insight into the fundamental physics of fission, most applications require an accurate estimate of the number of neutrons emitted per fission event. This observable is, however, particularly challenging within the EDF framework. Since the fragments are described by static HFB configurations, no intrinsic excitation is present at scission. For this reason, we consider configurations of two pre-fragments connected by a neck as thin as possible: the fragments are then maximally deformed with respect to their own GSs, so that their subsequent relaxation releases enough energy to account for prompt-neutron emission. This procedure introduces an intrinsic ambiguity in the definition of scission, and observables such as the total kinetic energy (TKE) or the fragment deformations can vary significantly depending on the chosen neck thickness. Variations of a few MeV in the TKE can translate into changes in the neutron multiplicity of about one neutron per fission event, corresponding to relative deviations of 20\% to 40\%.

To estimate the number of neutrons emitted by the fission fragments, we proceed as follows. We define a contour line on the fission PES corresponding to configurations with a sufficiently small neck size, that is smaller than the neck used as a frontier in the TDGCM calculation. The specific choice of the neck thickness will be discussed in Sect.~\ref{sec:tests_neck}, based on the predictive power of the resulting TKE distributions. Although a more realistic treatment of the TKE should include both the collective kinetic energy of the pre-fragments ~\cite{Tanimura2015,Bjelcic2026} and the nuclear interaction associated with the neck \cite{Abdurrahman2024}, we approximate the TKE by the Coulomb interaction between two point charges carrying the proton numbers of the light and heavy fragments\cite{Lemaitre2019}:
\begin{equation}
\mathrm{TKE} \approx \frac{197}{137}\frac{Z_{\rm L} Z_{\rm H}}{d_{\rm ch}} \ \ \mathrm{MeV},
\end{equation}
where $Z_{\rm L/H}$ denotes the proton number of the light/heavy fragment and $d_{\rm ch}$ is the distance between their proton centers of mass.

Once the $\mathrm{TKE}$ is determined, we compute the total excitation energy (TXE) as
\begin{equation}\label{txe_equation}
\mathrm{TXE} = E_{\rm GS}^{\rm CN} - \left(E_{\rm GS}^{L} + E_{\rm GS}^{H}\right) - \mathrm{TKE} + E_{\rm exc}^{\rm CN},
\end{equation}
where $E_{\rm GS}^{\rm CN}$, $E_{\rm GS}^{L}$, and $E_{\rm GS}^{H}$ denote the GS energies of the compound nucleus, light fragment, and heavy fragment, respectively. In the case of neutron-induced fission, the excitation energy of the compound nucleus is given by the sum of the neutron separation energy and the incident neutron energy, $E_{\rm exc}^{\rm CN} = S_n + E_n$, whereas for SF one simply has $E_{\rm exc}^{\rm CN}=0$. 

The same value of $E_{\rm exc}^{\rm CN}$ is used as the initial excitation energy of the collective wave packet propagated with FELIX. However, for SF, FELIX requires a finite excitation energy in order to prevent the wave packet from remaining localized near the GS. To effectively mimic the tunneling process, we therefore choose an initial energy lying 2~MeV below the highest fission barrier. As shown in Section~\ref{compar_pre}, the peak structure in all studied cases is well reproduced, and the results do not vary significantly (see Section~\ref{test_ini_ene}) for initial energies chosen around the primary (highest) barrier,

While phenomenological prescriptions are commonly employed to distribute the TXE among the fission fragments~\cite{Manailescu2011}, in this work we adopt a more microscopic approach. Using the nuclear level densities derived within the BSk27 Skyrme EDF~\cite{Goriely2013} for all relevant fragments and deformations and following the procedure of \cite{Lemaitre2021}, we determine the most probable energy partition by maximizing the product of fragment level densities with respect to the energy-sharing parameter $\alpha$. In practice, we write
\begin{equation}
\begin{aligned}
E^*_{\rm L} &= \alpha \, \mathrm{TXE}, \\
E^*_{\rm H} &= (1-\alpha)\, \mathrm{TXE},
\end{aligned}
\end{equation}
where $\alpha$ is fixed by the condition that the product of the level densities of both light and heavy fragment,
\begin{equation}
\rho_{\rm L}\!\big(E^*_{\rm L}, Q_{20}^{\rm L}\big)\,
\rho_{\rm H}\!\big(E^*_{\rm H}, Q_{20}^{\rm H}\big),
\end{equation}
is maximal.

Afterwards, the number of neutrons emitted by each fragment, $\nu(Z,A)$, is estimated through a sequential cascade process. The emission threshold is defined as
\begin{equation}
E_{\rm cost}(Z,A) = S_n(Z,A) + K_n,
\end{equation}
where $S_n$ is the neutron separation energy obtained from the BSkG3 mass table (i.e., evaluated at the fragment GS), and $K_n$ is the average kinetic energy carried away by the emitted neutron, taken as $K_n = 2T$ \cite{Terrell59,Vogt2011}, where the nuclear
temperature $T$ is that associated with the fragment excitation energy
within the microscopic statistical model of
Ref.~\cite{Demetriou2001}, as tabulated for the BSk27-based fragment level
densities of Ref.~\cite{Lemaitre2019}.

A fragment with excitation energy $E^*(Z,A)$ emits a neutron as long as $E^* \ge E_{\rm cost}$. After each emission, the excitation energy is updated according to
\begin{equation}
E^*(Z,A-1) = E^*(Z,A) - E_{\rm cost}(Z,A),
\end{equation}
and the cascade is iterated until the available excitation energy falls below the emission threshold. We do not consider neutron emission, which occurs after the fragments are fully separated. On a final step, the average neutron multiplicity $\nu(Z,A)$ is used to correct the pre-neutron emission yields. 

We are aware that a more refined treatment of the cascade process would require accounting for the octupole deformation of the fragments and using neutron separation energies evaluated at the corresponding deformed configurations. Ongoing work within the BSkG3 framework aims to provide this information in a consistent manner. 

Considering $\nu(Z,A)$ as the average neutron multiplicity, we assume that neutron emission fluctuations follow a Poisson distribution~\cite{Lee2022}, so that the probability to emit $n$ neutrons is given by
\begin{equation}
P_n(n| \nu) = \frac{\nu^n}{n!}\, e^{-\nu}.
\end{equation}
In practice, the distribution is evaluated up to a finite cutoff $n_{\max}=20$ and renormalized accordingly. The post-neutron emission yields are then obtained as a probabilistic redistribution of the pre-neutron emission yields,
\begin{equation}
Y_{\text{post}}(Z,A') =
\sum_{A \ge A'} Y_{\text{pre}}(Z,A)\; P(A - A' \mid \nu(Z,A))
\end{equation}
with $A'=A-n$.

\section{Sensitivity tests}\label{tests}

\subsection{Number of particles in the neck}
\label{sec:tests_neck}

As there is no universal definition of scission, we analyze  the impact on the main observables of selecting a specific scission contour along the PES. We focus on the pre-neutron fission yields and the TKE distributions. All the results shown here concern the convoluted yields using the optimal set of parameters $(w_Z, w_A, \sigma_Z, \sigma_A, \delta_{\rm oe})$.

Using the PES of $^{252}$Cf and setting the initial energy of the collective wave packet equal to its axial primary BSkG3 fission barrier, $B_f = 8.37$ MeV, we can effectively emulate the fission reaction of $^{251}$Cf induced by neutrons of energy $E_n \approx 2.2$ MeV, since $S_n(^{252}\mathrm{Cf}) = 6.17$ MeV~\cite{Wang2021}.

\begin{figure}[htbp]
\begin{center}
\includegraphics[width=\linewidth]{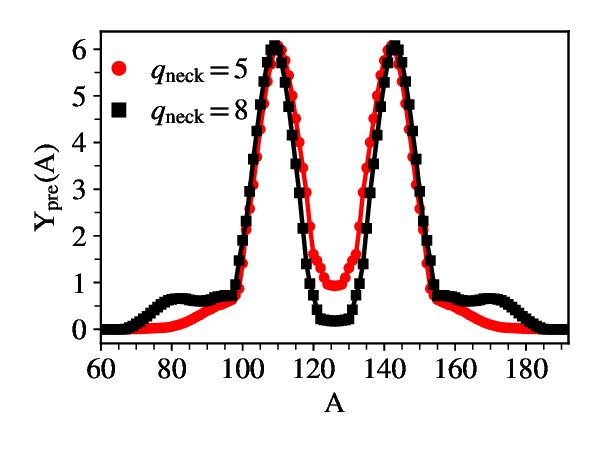}
\end{center}
\caption{\label{Cf252_yields_neck} Pre-neutron mass yield, $Y_{\rm pre}(A)$, of the compound nucleus $^{252}$Cf obtained within the BSkG3+TDGCM framework at $E_{\rm exc}^{\rm CN}=8.37$ MeV.
}
\end{figure}

In Fig.~\ref{Cf252_yields_neck}, we show the mass yields obtained with FELIX, normalized to 200\%, using frontiers of the simulation domain defined by $q_{\rm neck}=5$ and $q_{\rm neck}=8$. In both cases, the calculations predict predominantly asymmetric fission, although with several notable differences: the frontier associated with the thicker neck configuration yields a negligible contribution from the symmetric fission mode; the same definition also produces a small contribution from a more asymmetric secondary fission mode, with peaks located around $A_L \approx 80$ and $A_H \approx 172$; and the main asymmetric peaks are slightly more separated than in the case of $q_{\rm neck}=5$, although the difference amounts to only about two mass units. 

\begin{figure}[htbp]
\begin{center}
\includegraphics[width=\linewidth]{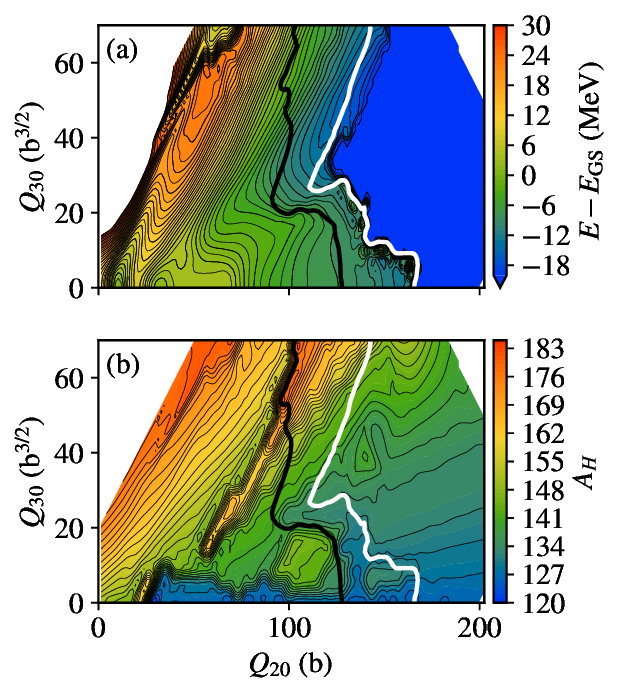}
\end{center}
\caption{\label{Cf252_E_AH} BSkG3 PES in the $(Q_{20}, Q_{30})$ collective space of $^{252}$Cf shown relative to (a) the GS energy; (b) the mass number of the heavy fission fragment, $A_{\rm H}$. The white and black contours indicate configurations corresponding to $q_{\rm neck} = 5$ and 8, respectively.}
\end{figure}

To clarify the origin of these differences, Fig.~\ref{Cf252_E_AH} shows (a) the PES and (b) the heavy-fragment mass $A_H$ as functions of the collective coordinates $(Q_{20},Q_{30})$. In both panels, the scission contours associated with necking conditions of 5 and 8 particles are superimposed as white and black lines, respectively.
Panel (b) indicates that the thinner-neck frontier ($q_{\rm neck}=5$) lies much closer to the region where the PES exhibits the abrupt energy drop associated with neck rupture. Moreover, the heavy-fragment masses predicted along this contour differ substantially from those obtained with the thicker-neck, especially at large octupole deformations. In particular, while the $q_{\rm neck}=8$ contour extends toward configurations with $A_H \approx 180$, the $q_{\rm neck}=5$ contour only reaches values up to about $A_H \approx 160$. Consequently, only the former can generate non-negligible yields associated with more asymmetric fission modes.

Fig.~\ref{Cf252_E_AH}(a) also helps explain the different predictions obtained for the symmetric fission channel. Since $q_{\rm neck}=8$ contour is located closer to the GS region and the collective wave packet predominantly evolves toward asymmetric scission configurations, the flux is absorbed before the wave packet can significantly populate scission configurations around $Q_{30}=0$. By contrast, a more distant frontier allows the wave packet to propagate toward larger quadrupole deformations, reaching the lower-right region of the PES, where symmetric scission configurations live.

The position of the scission line affects not only the fragment yields but also the resulting TKE distributions: more compact configurations lead to smaller fragment separations, hence to larger Coulomb repulsion and higher TKE. For comparison with experimental data, the TKE distributions are obtained by folding the calculated TKE values with the same Gaussians as in Eq.~\eqref{eq:smooth_gaus}. In this framework, the scission configurations determining the TKE are assumed to be insensitive to whether the fission is spontaneous or neutron-induced. The reaction dependence is instead incorporated through $E_{\rm exc}^{\rm CN}$ used to initialize the evolution of the collective wave packet across the PESs.

\begin{figure}[htbp]
\begin{center}
\includegraphics[width=\linewidth]{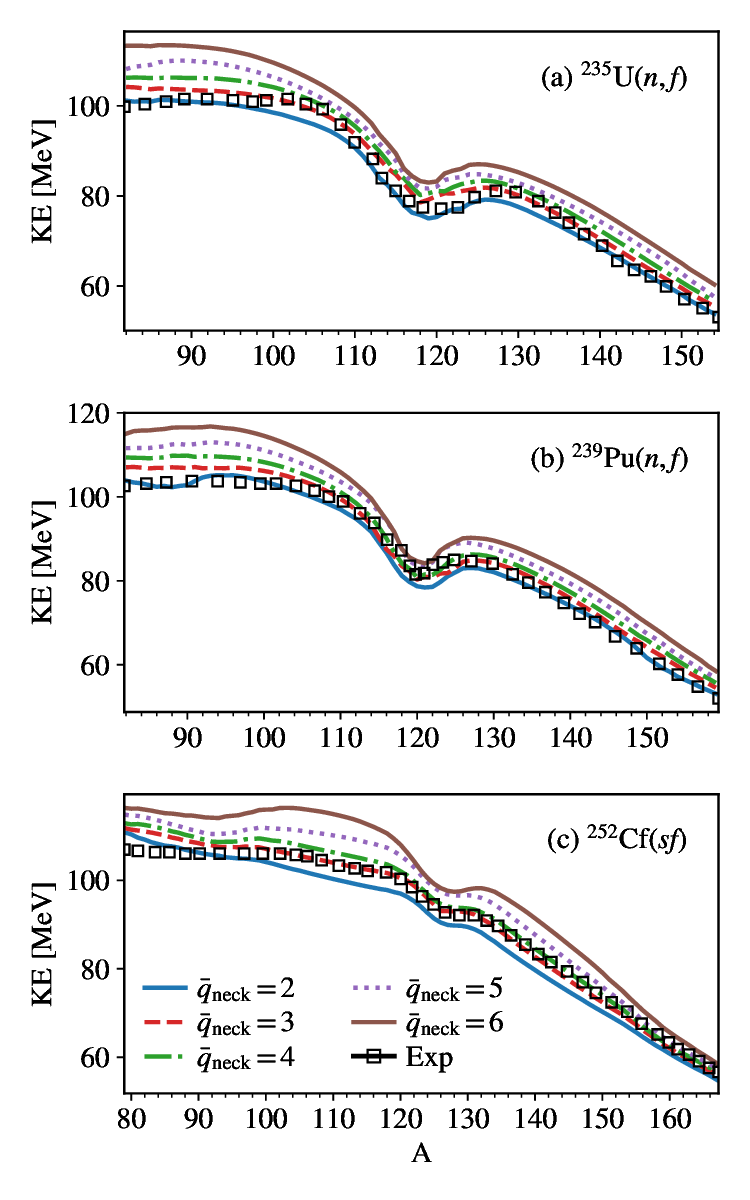}
\end{center}
\caption{\label{TKE_necks} Pre-neutron kinetic energy distributions, KE, see Eq.~\eqref{eq:ke}, for three selected cases, for different average neck sizes at scission, compared with experimental data \cite{Romano10,Nishio95,Henschel81}.
}
\end{figure}

Assuming that both fragments have equal and opposite momenta in the center-of-mass frame, the kinetic energy of the fragment with mass number $A$ is given by
\begin{equation}\label{eq:ke}
\mathrm{KE} = \frac{A_{\rm CN}-A}{A_{\rm CN}}\mathrm{TKE}.
\end{equation}
Fig.~\ref{TKE_necks} shows the KE distributions obtained for different sets of scission configurations characterized by their neck sizes. The results are compared with experimental distributions for neutron-induced fission of $^{235}$U~\cite{Romano10} (a) and $^{239}$Pu~\cite{Nishio95} (b), as well as for the SF of $^{252}$Cf~\cite{Henschel81} (c). In particular, we select configurations satisfying $\bar{q}_{\rm neck} \pm 0.5$, with $\bar{q}_{\rm neck} = 2, 3, 4, 5$ and 6, corresponding to configurations in the vicinity of scission. These points are further restricted to lie within 10 grid points of the interpolation mesh ($\Delta Q_{20} = \Delta Q_{30} = 1.5$) from a fully separated configuration defined by $q_{neck}\leq 0.1$, thereby ensuring that the selected states remain close to the neck-rupture region.

We observe that all sets exhibit the same qualitative trend, including the characteristic kink at $A = A_{\rm CN}/2$, as seen in the experimental distributions. However, a systematic upward shift of up to more than 15~MeV is found for the lightest fragments when comparing configurations with the thickest and thinnest necks.

Overall, we find that configurations with neck values between 2.5 and 3.5 particles provide the best global description of experimental data for the three cases considered. We therefore adopt this prescription for the large-scale generation of the FFDs. Note
that the Coulomb interaction between the pre-fragments is evaluated from their point proton densities rather than from the charge densities; the difference between the two is small and absorbed by the calibration of the neck criterion against the measured TKE. In Sect. \ref{compar_tke} we will provide the mean values of the three distributions analysed here and extend it to other fission reactions in the actinide region.

\subsection{Initial energy of the collective wave packet}\label{test_ini_ene}

Across the ensemble of BSkG3 fission PESs \cite{Sanchez2026b}, we observe a wide variety of topographies, ranging from systems with extreme fission barriers exceeding 15 MeV to cases in which the primary barrier is nearly vanishes, below 0.5 MeV. This strong structural diversity motivates an explicit investigation of how the TDGCM behaves under different initial conditions of the collective wave packet. To this end, we analyze two extreme cases within the Th isotopic chain: $^{202}$Th and $^{274}$Th, for which the primary axial fission barriers computed with the BSkG3 EDF are 1.4 MeV and 17 MeV, respectively.

\begin{figure}[htbp]
\begin{center}
\includegraphics[width=\linewidth]{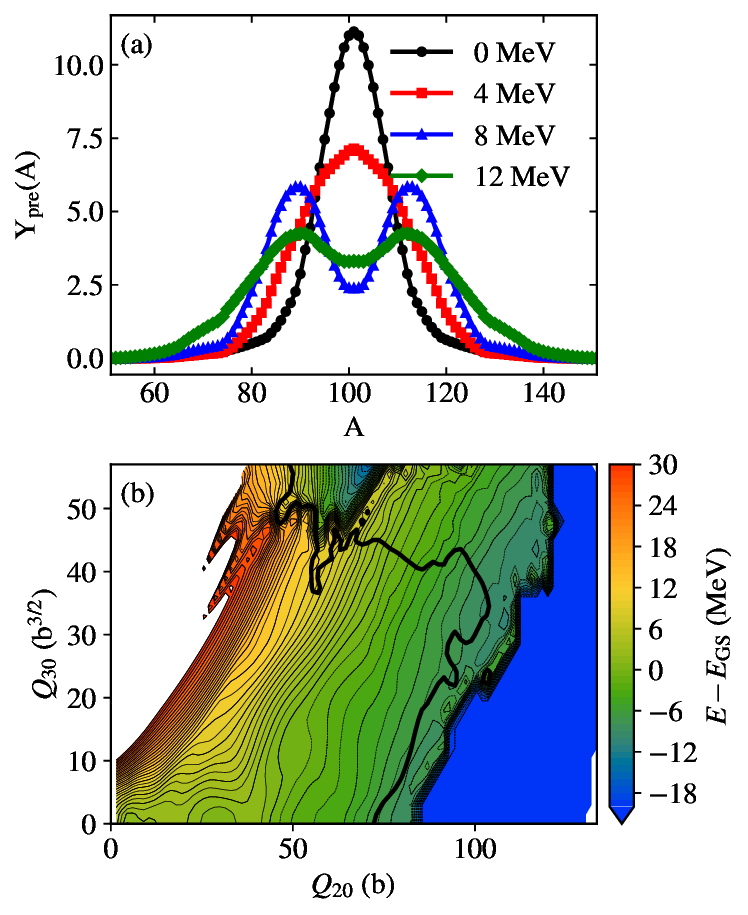}
\end{center}
\caption{\label{Th202_yield_pes} (a) Pre-neutron mass yields of $^{202}$Th obtained from BSkG3+TDGCM and (b) BSkG3 PES in the $(Q_{20}, Q_{30})$ collective space. The black line corresponds to the scission contour at $q_{\rm neck} = 6$.
}
\end{figure}

In Fig.~\ref{Th202_yield_pes}(a), we show the mass yields of the compound nucleus $^{202}$Th obtained at excitation energies $E_{\rm exc}^{\rm CN} = 0$, $4$, $8$, and $12$ MeV. In panel (b), we present the BSkG3 PES together with the neck contour defining the boundary of the simulation domain. At low excitation energy, the dominant fission mode is symmetric, as the wave packet remains concentrated along the $Q_{30}=0$ axis from which it originates. As the excitation energy increases, the wave packet spreads more broadly across the collective space. At $8$ MeV, asymmetric fission channels become dominant, reflecting the larger number of accessible fragmentation pathways compared to the unique symmetric mode. At $12$ MeV we observe a reduced contrast between the symmetric and the asymmetric fission modes, as the wave-packet evolution becomes less sensitive to the underlying PES topography~\cite{Regnier19}.

\begin{figure}[htbp]
\begin{center}
\includegraphics[width=\linewidth]{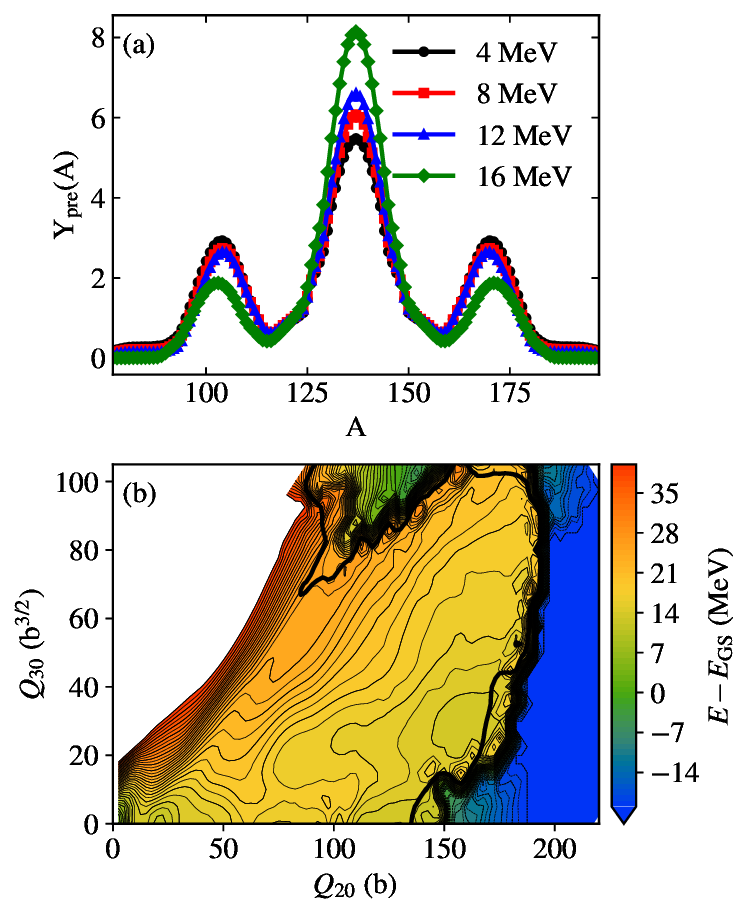}
\end{center}
\caption{\label{Th274_yield_pes} Same as in Fig.~\ref{Th202_yield_pes} for $^{274}$Th.}
\end{figure}

Fig.~\ref{Th274_yield_pes} illustrates the complementary regime in which the energy of the wave packet lies below it. As in Fig.~\ref{Th202_yield_pes}, panel (a) and (b) show the mass yields and the associated PES, respectively. In this case, the excitation energy of the compound nucleus has been set to $E_{\rm exc}^{\rm CN}=4,8,12,16$ MeV. From Fig.~\ref{Th274_yield_pes}(a), we observe that the dominant symmetric peak receives contributions from the exit channel located around $Q_{30} \simeq 30$~b$^{3/2}$: since this channel is connected to a broad range of scission configurations at moderate octupole deformation, it produces the wide central peak around $A \simeq 137$ rather than a narrow structure. In contrast, the asymmetric peak originates from the upper-right region of the PES: part of the wave packet evolves beyond the symmetric exit channel, towards $Q_{30} \simeq 80$~b$^{3/2}$, where the strong octupole deformation induces the asymmetric mass split with peaks around $A_L = 104$ and $A_H = 170$.

Interestingly, the integrated flux across the frontier at the final stage of the time evolution indicates that only a very small fraction of the wave packet reaches scission: it amounts to $2.67\cdot10^{-9}$, $3.29\cdot10^{-7}$, $4.81\cdot10^{-6}$, and $4.52\cdot10^{-3}$ for $E_{\rm exc}^{\rm CN}=4$, $8$, $12$, and $16$ MeV, respectively. However, even though the excitation energies lie below the primary fission barrier, causing the wave packet to remain largely trapped near the GS, the small leakage through the frontier is still sufficient to produce reasonable FFDs. Nuclei with such high fission barriers are very unlikely to undergo fission; hence the impact of any of these yields is expected to be negligible on astrophysical applications. 

\section{Comparison with the experiment}\label{compar}
\subsection{Pre-neutron emission FFDs}\label{compar_pre}

In this section, we assess the ability of the BSkG3+TDGCM framework to describe experimental pre-neutron emission FFDs. This type of distribution provides a more direct benchmark than post-neutron emission yields, since it does not require an explicit description of fragment properties after de-excitation.

\begin{figure*}[htbp]
\begin{center}
\includegraphics[width=\linewidth]{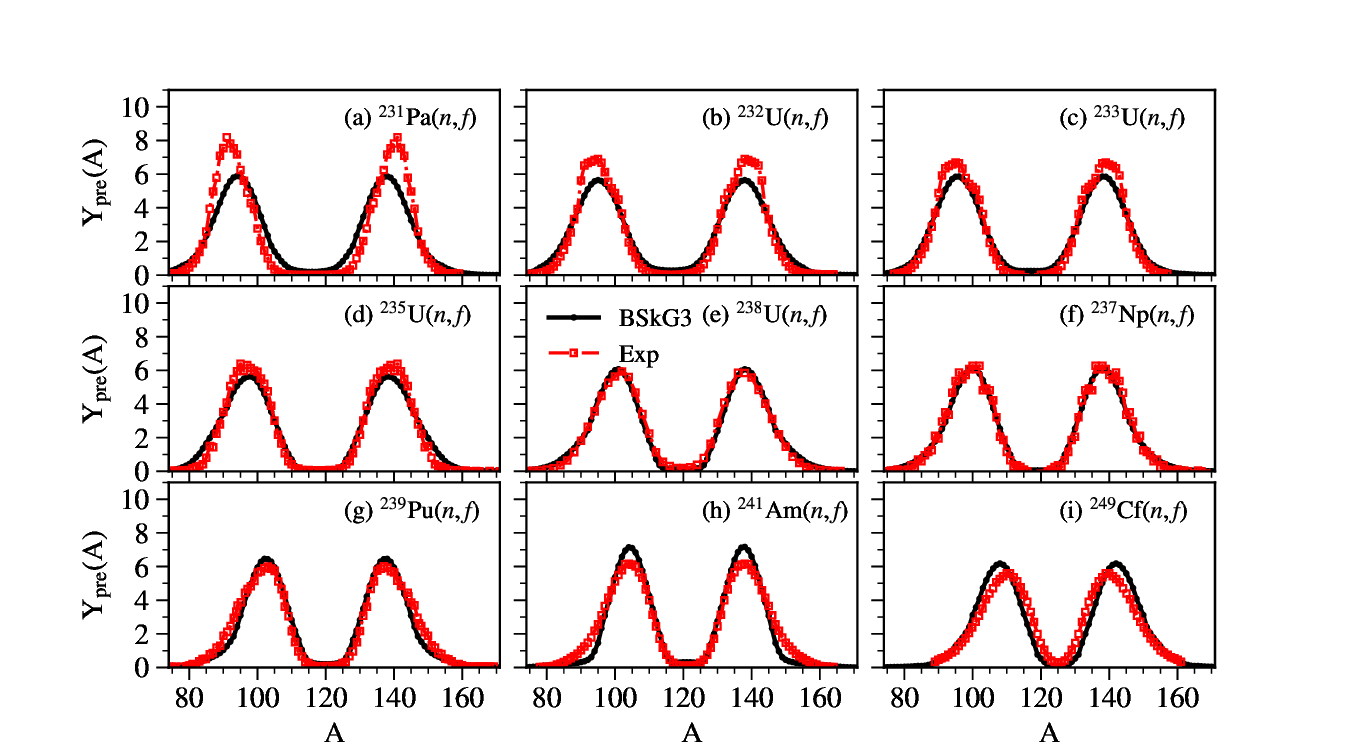}
\end{center}
\caption{\label{th_n-ind_pre} BSkG3+TDGCM pre-neutron emission mass yields for thermal neutron-induced fission, compared with experiment.
The experimental distributions were taken from~\cite{Asghar1978,Asghar1981,Romano10,Zoeller95,Hambsch2000,Wagemans1984,Asghar1980,IAEA1974}.}
\end{figure*}

\begin{figure*}[htbp]
\begin{center}
\includegraphics[width=0.9\linewidth]{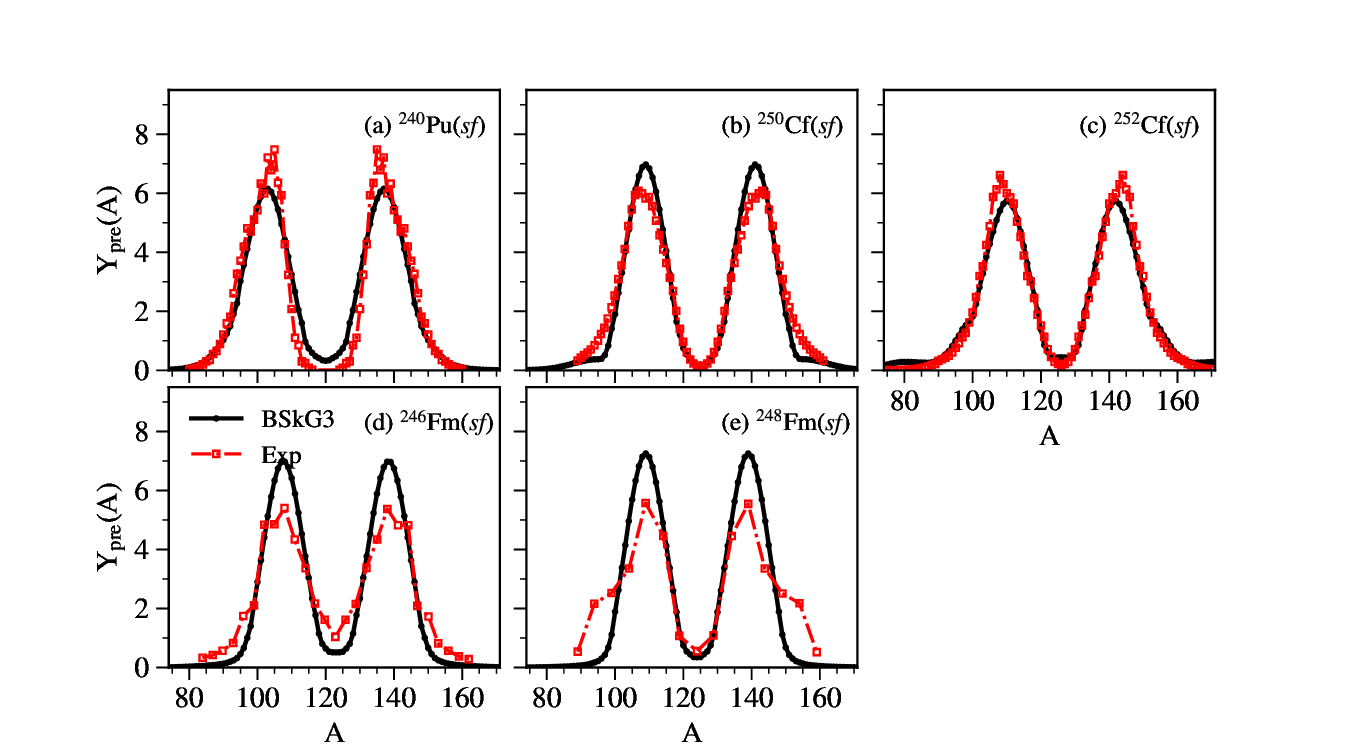}
\end{center}
\caption{\label{sf_pre_A} Same as in Fig. \ref{th_n-ind_pre} but for SF yields. The experimental distributions were taken from~\cite{Dematte1997,IAEA1974,Zeynalov2011,Hoffman1980}.
}
\end{figure*}

Given that the TDGCM approach is most reliable in the vicinity of the fission barrier~\cite{Regnier19}, we perform a global calibration restricted to thermal $n-$induced fission data. The optimal parameters governing the Gaussian convolution and the odd-even staggering correction, Eqs.~(\ref{eq:smooth_gaus})--(\ref{eq:oe_stag}), are determined from experimental thermal neutron-induced fission mass yields for $^{231}$Pa, $^{232,233,235,238}$U, $^{237}$Np, $^{240}$Pu, $^{241}$Am, and $^{249}$Cf and charge yields for $^{235}$U, $^{239}$Pu.
The initial energy of the wave packet is taken to be equal to the
experimental $S_n$~\cite{Wang2021}. For the nuclei considered here,
this choice places the wave packet slightly below the axial primary
fission barrier predicted by BSkG3, typically by about 1~MeV, with
the largest offsets found for $^{238}$U ($S_n = 4.8$~MeV vs.
$B_f = 7.3$~MeV) and $^{241}$Am ($S_n = 5.5$~MeV vs. $B_f = 8.0$~MeV). As shown in Sect.~\ref{test_ini_ene}, the resulting FFDs
depend only weakly on the precise initial energy as long as it
remains in the vicinity of the primary barrier. The results are shown in Fig.~\ref{th_n-ind_pre}.

We find overall good qualitative agreement with the experimental distributions in terms of both peak heights and positions. The largest deviation is observed for $^{231}$Pa, where the BSkG3 peaks are slightly shifted toward smaller mass asymmetry and are approximately a factor of $\sim 1.4$ smaller than the experimental ones. The second-largest difference is found in $^{232}$U, where the predicted peak heights are again lower than the experimental values, although the peak positions are well reproduced. 

\begin{figure}[htbp]
\begin{center}
\includegraphics[width=0.85\linewidth]{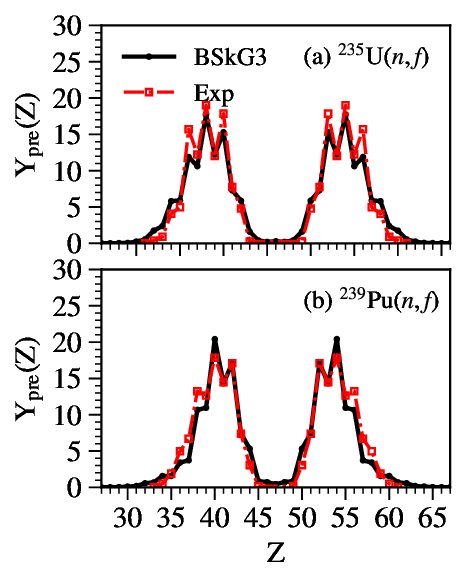}
\end{center}
\caption{\label{ind_pre_Z} Same as in Fig. \ref{th_n-ind_pre} but for the charge yields. The experimental distributions were taken from~\cite{Lang1980,Schmitt1984}.
}
\end{figure}

We also find good agreement in the description of the charge distributions. Figure~\ref{ind_pre_Z} shows the calculated charge yields in comparison with the available experimental data. Note that these two compound nuclei, $^{236}\mathrm{U}$ and $^{240}\mathrm{Pu}$, were used to calibrate the odd-even staggering correction.

While the TDGCM framework is well suited for describing post-barrier dynamics, its application to SF is less straightforward. In SF, the compound nucleus is initially in its GS, and the subsequent evolution proceeds via quantum tunneling through the multidimensional fission barrier. To emulate this regime within our setup, we initialize the collective state with an energy approximately 2 MeV below the fission barrier.

Since the experimental $S_n$ considered lie, for most cases,
within less than 1 MeV of the primary axial fission barrier, the
SF and thermal neutron-induced initializations can end up close in
energy to each other, and below the barrier in both cases. This is the
case, for instance, of the compound nuclei $^{250}$Cf or $^{240}$Pu.
The similarity of the corresponding pre-neutron FFDs is therefore
largely a consequence of this common near-barrier starting point
rather than an independent prediction, the FFDs being insensitive to
variations of the initial energy of a few MeV around the barrier, see
Sect.~\ref{test_ini_ene}. The genuine differences between SF and
neutron-induced fission are instead absorbed by
$E_{\mathrm{exc}}^{\mathrm{CN}}$ in Eq.~(\ref{txe_equation}): they
materialize in the TXE and hence in the prompt neutron
multiplicities and post-neutron emission FFDs, which depend on the
reaction mechanism. Resolving finer differences between both
mechanisms is beyond the accuracy targeted for the astrophysical
applications motivating this dataset.

In Fig.~\ref{sf_pre_A} we compare the BSkG3+TDGCM fission fragment mass yields with experimental data for $^{240}$Pu, $^{250,252}$Cf and $^{246,248}$Fm. We do not observe significant differences compared with the modelling of the $n-$induced FFDs. The only notable exception is $^{248}$Fm, for which the predicted peaks are narrower than in the experimental data. For the remaining nuclei, we obtain a similar level of qualitative agreement in terms of both peak positions and peak heights.

\subsection{TKE distributions}\label{compar_tke}

In Sect.~\ref{sec:tests_neck}, we described the neck criterion for extracting the fragment properties at scission. We found that the TKE distributions in closest agreement with experimental data were obtained for configurations containing between 2.5 and 3.5 particles in the neck. For these configurations, the mean $\overline{\mathrm{TKE}}$, was found to be 171.87, 179.91, and 184.11 MeV for $^{236}$U, $^{240}$Pu, and $^{252}$Cf, respectively. These values are in close agreement with the corresponding experimental measurements of 171 MeV~\cite{Romano10}, 178.90 MeV~\cite{Nishio95}, and 184.07 MeV~\cite{Henschel81}, respectively. The resulting root-mean-square deviation is only 0.77~MeV, which is small when compared with the  discrepancies at the extremes of the TKE distributions visible in Fig.~\ref{TKE_necks}. However, these discrepancies occur in regions where the pre-neutron emission yields are negligible and therefore have little impact on the yield-weighted mean value.

We hypothesize that the nuclear energy stored in the neck of these configurations is comparable in magnitude to the collective kinetic energy of the pre-fragments, such that both contributions effectively compensate each other in the resulting TKE. However, a more rigorous analysis, explicitly accounting for both energy contributions, is required to determine the origin of this agreement.

\begin{figure}[htbp]
\begin{center}
\includegraphics[width=\linewidth]{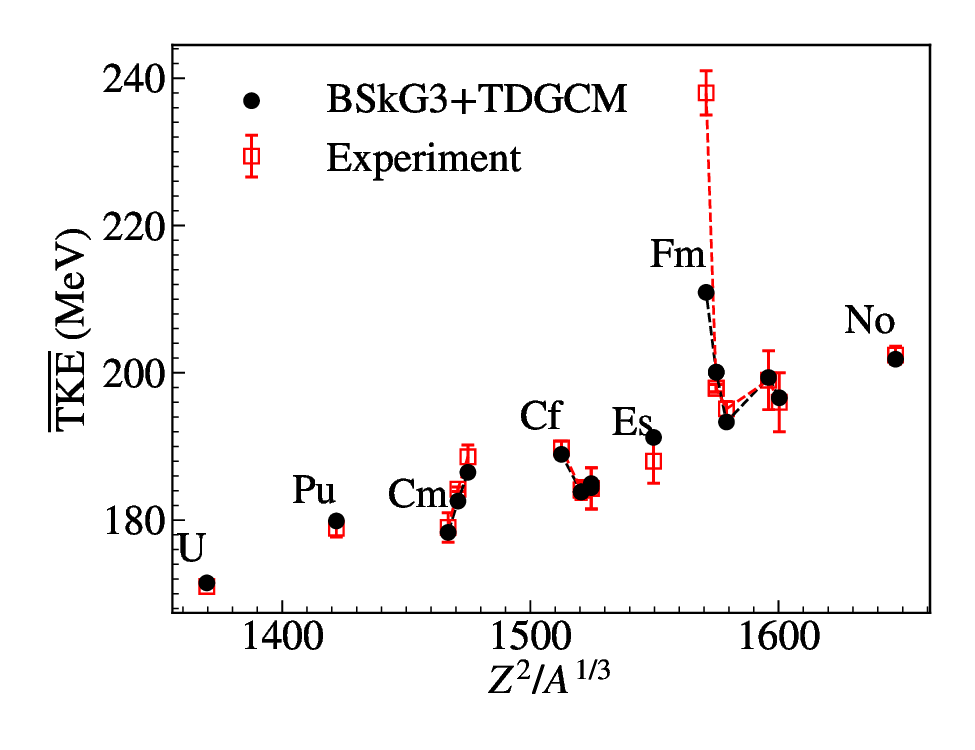}
\end{center}
\caption{\label{tke_bskg3_vs_exp} Mean TKE for $(n,f)$ and SF reactions calculated using BSkG3+TDGCM along with the experimental values~\cite{Romano10,Nishio95,Henschel81,Hoffman1980b,Brandt1963,Pleasonton1973,Schmidt1983}.}
\end{figure}

We extended the analysis to include more cases of both 
$(n,f)$ and SF nuclei for which experimental data are available. The results, shown in Fig.~\ref{tke_bskg3_vs_exp} as a function of the fissility parameter $Z^2/A^{1/3}$, demonstrate that BSkG3+TDGCM accurately reproduces three key features simultaneously: (i) the overall increase of $\overline{\mathrm{TKE}}$ with increasing fissility; (ii) its variation along individual isotopic chains, as illustrated for Cm, Cf, and Fm; and (iii) the pronounced peak for $^{258}$Fm, associated with the symmetric fission mode. For the latter case, however, the calculated value underestimates the experimental one by approximately 20 MeV. This discrepancy can be traced back to the global fit of the Gaussian parameters, which results in a broader mass distribution than the narrow peak observed experimentally, as illustrated in Fig.~\ref{sf_post_A}(k).

The overall root-mean-square deviation from experimental data is 6.5 MeV. While this level of accuracy may limit the competitiveness of the present global model for applicoations requiring high-precision nuclear data, the overall agreement with experiment and the successful reproduction of systematic trends across different isotopic chains are encouraging. We are not aware of a directly comparable global root-mean-square deviation for the mean TKE reported by other large-scale microscopic fission models. The only global figure we are aware of is the $\sim 2.5$~MeV rms of
the empirical parametrization of Ref.~\cite{Denisov2023}, which is fitted to the 728 experimental TKEp values on which its deviation is computed. We note, however, that this compilation deliberately excludes the compact symmetric fission of nuclei such as $^{258}$Fm, whose measured TKE values lie far above any smooth function of $Z^2/A^{1/3}$.

\subsection{Neutron multiplicities and post-neutron emission FFDs}

While predictions of pre-neutron emission FFDs based on EDF approaches are relatively common in the literature~\cite{Goutte2005,Regnier19,Sadhukhan2016,Huang2024,Marevic2025}, calculations of neutron multiplicities and post-neutron emission fragment yields remain considerably more limited. 

\begin{figure}[htbp]
\begin{center}
\includegraphics[width=0.85\linewidth]{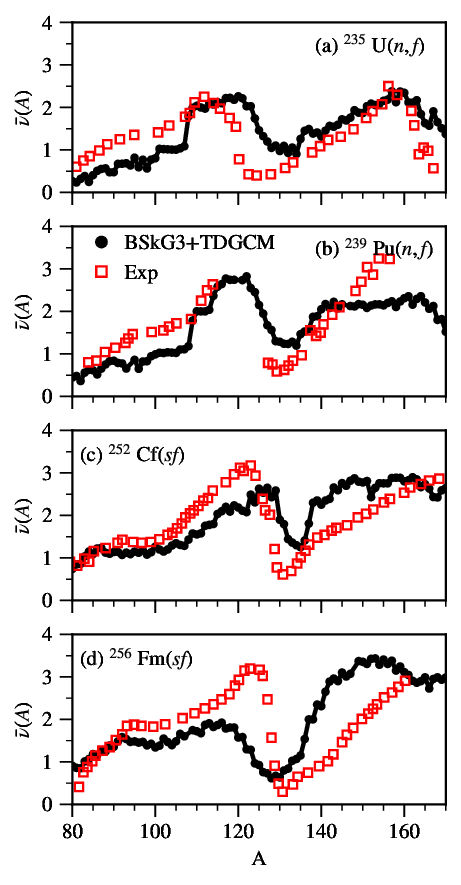}
\end{center}
\caption{\label{nuA_combined} Average number of emitted neutrons, $\bar{\nu}$, as a function of fragment mass, calculated with BSkG3+TDGCM and compared to experimental data~\cite{Vorobyev2010,Nishio95,Dushin2004,Gindler79}.}
\end{figure}

\begin{figure*}[htbp]
\begin{center}
\includegraphics[width=\linewidth]{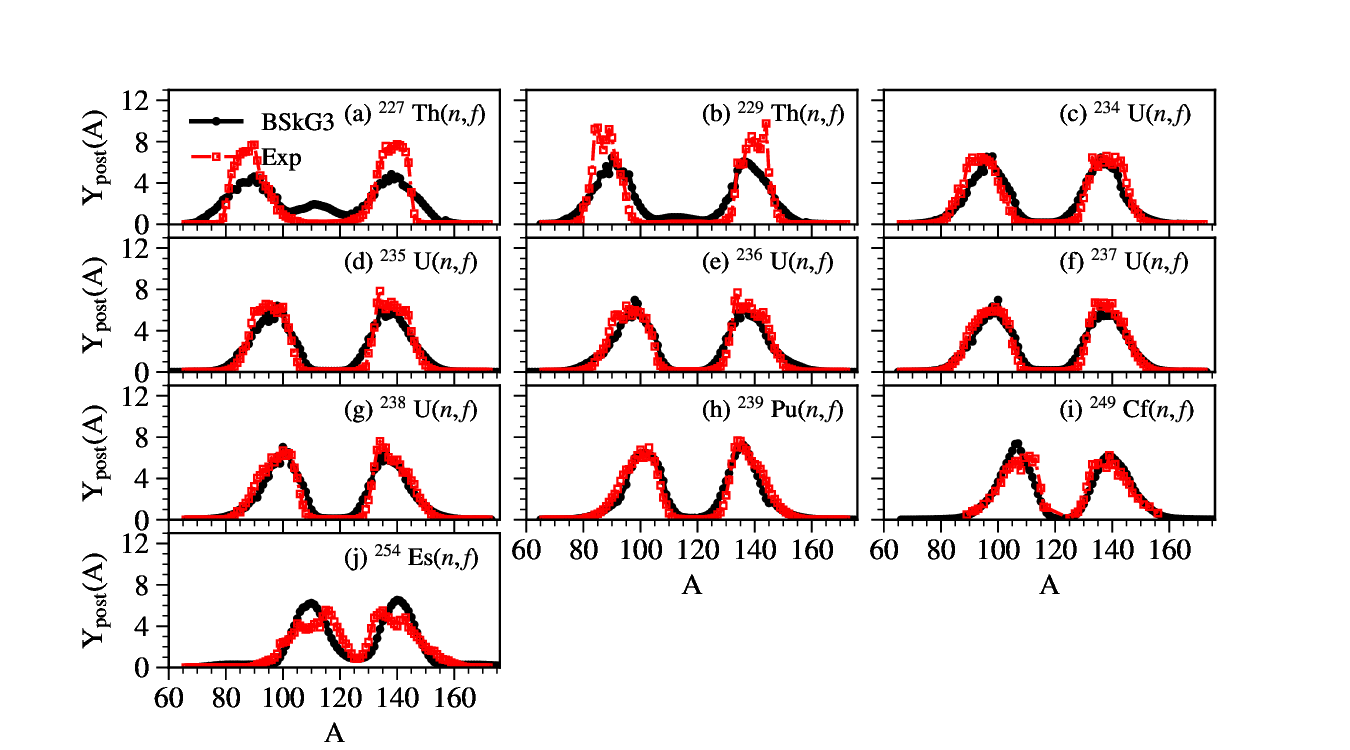}
\end{center}
\caption{\label{th_n-ind_post_A} Comparison of BSkG3+TDGCM post-neutron emission mass yields for thermal neutron-induced fission with experiment~\cite{Brown2018,Dickens1981}.
}
\end{figure*}

\begin{figure*}[htbp]
\begin{center}
\includegraphics[width=\linewidth]{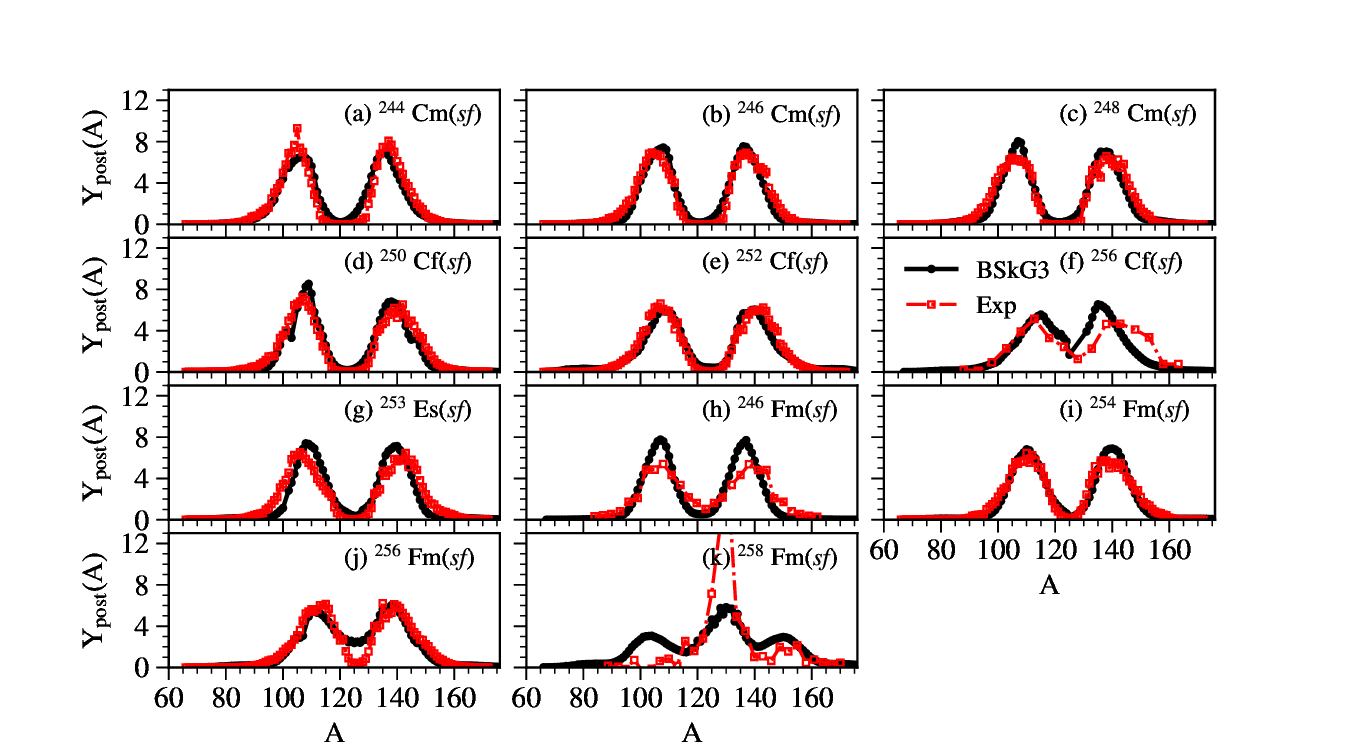}
\end{center}
\caption{\label{sf_post_A} Same as in Fig. \ref{th_n-ind_post_A} but for SF yields. The experimental distributions were taken from~\cite{Brown2018,Hoffman1980b,Hoffman1980}.
}
\end{figure*}

Figure~\ref{nuA_combined} shows the average neutron multiplicity as a function of the fragment mass for the thermal neutron-induced fission of $^{235}$U (a) and $^{239}$Pu (b), as well as for the SF of $^{252}$Cf (c) and $^{256}$Fm (d). In all four cases, the characteristic sawtooth pattern is reproduced, including the maxima preceding the decrease in neutron emission around $A \approx 120\text{--}130$, although with varying levels of quantitative agreement. In both SF cases, an underestimation of $\bar{\nu}$ is observed, while the heavier fragments are predicted to emit more neutrons than experimentally found. This discrepancy becomes more pronounced as $A$ approaches $A_{\rm CN}/2$. This suggests that the TXE partition might be biased, with a tendency to favor an excessive allocation of excitation energy to the heavier fragments. Nonetheless, the overall agreement with experimental data remains reasonably good. In Table~\ref{tab:nu_all} we summarize the average number of neutrons emitted per fission event for several fissioning systems and compare them with the corresponding experimental values.

The largest discrepancies are observed for the Th isotopes, likely due to the overestimate of the symmetric fission mode in the calculated fragment distributions, and for the SF of $^{253}$Es. Overall, the root-mean-square deviation amounts to 0.29 neutrons for neutron-induced fission and 0.32 neutrons for spontaneous fission, indicating a similar quality of description for both reaction mechanisms. We note that no additional fitting was performed at this stage. This contrasts with other models, which adjust the nuclear temperature ratio $T_{\rm L}/T_{\rm H}$ separately for each pair of light and heavy fragments~\cite{Tudora2024}. All ingredients used in the present approach are derived from a microscopic many-body framework employing BSk and BSkG functionals.

\begin{table}[h]
\centering
\caption{Average number of prompt neutrons emitted per fission event $\bar{\nu}_{\rm fis}$ for neutron-induced and spontaneous fission, calculated with BSkG3+TDGCM and compared to experimental values~\cite{Brown2018,Schmidt1983,Thompson1970,Stoughton1973,Santi2008,Svirikhin2012,Svirikhin2010,Hoffman1976}.}
\label{tab:nu_all}
\begin{tabular}{c c c c c c}
\hline
 & Exp. & BSkG3 & 
 & Exp. & BSkG3 \\
\hline
$^{227}$Th$(n,f)$ & 2.06 & 1.50 & $^{244}$Cm$(sf)$ & 2.73 & 2.87 \\
$^{229}$Th$(n,f)$ & 2.15 & 1.51 & $^{246}$Cm$(sf)$ & 3.20 & 3.17 \\
$^{234}$U$(n,f)$  & 2.35 & 2.19 & $^{248}$Cm$(sf)$ & 3.14 & 3.64 \\
$^{235}$U$(n,f)$  & 2.35 & 2.23 & $^{250}$Cf$(sf)$ & 3.51 & 3.74 \\
$^{236}$U$(n,f)$  & 2.35 & 2.22 & $^{252}$Cf$(sf)$ & 3.76 & 3.69 \\
$^{237}$U$(n,f)$  & 2.40 & 2.35 & $^{253}$Es$(sf)$ & 4.70 & 4.07 \\
$^{238}$U$(n,f)$  & 2.40 & 2.28 & $^{244}$Fm$(sf)$ & 3.30 & 3.35 \\
$^{239}$Pu$(n,f)$ & 2.86 & 2.86 & $^{246}$Fm$(sf)$ & 3.55 & 3.31 \\
$^{249}$Cf$(n,f)$ & 4.07 & 4.13 & $^{254}$Fm$(sf)$ & 3.94 & 3.50 \\
$^{254}$Es$(n,f)$ & 4.08 & 4.32 & $^{256}$Fm$(sf)$ & 3.70 & 3.93 \\
                  &      &      & $^{252}$No$(sf)$ & 4.06 & 3.80 \\
\hline
\hline
\end{tabular}
\end{table}

Figure~\ref{th_n-ind_post_A} compares the BSkG3+TDGCM post-neutron-emission FFDs for thermal-neutron-induced fission with evaluated or experimental yield data for $^{227,229}$Th, $^{234\text{--}239}$U, $^{239}$Pu, $^{254}$Es and $^{249}$Cf. Additionally, Fig.~\ref{sf_post_A} presents the post-neutron-emission FFDs for SF. In particular, we compare our results with experimental or evaluated data for $^{244,246,248}$Cm, $^{250,252,256}$Cf, $^{253}$Es, and $^{246,254,256,258}$Fm. The widths, heights, and positions of the peaks are generally well reproduced across the different isotopic chains, with the exception of the Th isotopes, shown in Fig. \ref{th_n-ind_post_A}(a)-(b). Even in these cases, the positions of the asymmetric fission peaks remain consistent with experimental data. We also reproduce the transition from asymmetric to symmetric fission observed in the Fm isotopes. However, BSkG3+TDGCM predicts this transition to be somewhat smoother. In particular, for $^{256}$Fm, shown in Fig.~\ref{sf_post_A}(j), BSkG3+TDGCM still predicts a significant contribution from the symmetric fission mode, in contrast to experimental data. In addition, the symmetric peak in $^{258}$Fm, shown in Fig.~\ref{sf_post_A}(k), becomes smeared out, with a noticeable contribution from the asymmetric mode around $A=105$ and $A=150$. These two discrepancies could be further mitigated by adopting smaller values of $w_Z$ and $w_A$, thereby reducing the degree of peak smearing. 

\section{Large-scale results}\label{large_scale_section}

To generate a large-scale set of fission yields relevant to astrophysical applications, we follow the approach described in Ref.~\cite{Lemaitre2021} and fix the excitation energy of the compound nucleus at a representative value intermediate between those characteristic of neutron-induced and $\beta$-delayed fission, i.e. we set $E_{\rm exc}^{\rm CN} = 8$ MeV. 

In the analysis, we focus on even-even nuclei, though odd-mass and odd-odd systems have also been calculated. The region of the nuclear chart considered encompasses 1800 nuclei with $90 \leq Z\leq 110$ lying between the BSkG3 proton and neutron drip lines. Indeed in typical conditions found during the $r$-process nucleosynthesis \cite{Goriely15}, elements lighter than Th are not expected to undergo fission and the production of nuclei beyond Ds is found to be strongly suppressed when considering BSkG3 fission properties. The complete dataset obtained in this work is made publicly available through a dedicated repository at {\it https://www.astro.ulb.ac.be/bruslib}.

\begin{figure}[htbp]
\begin{center}
\includegraphics[width=\linewidth]{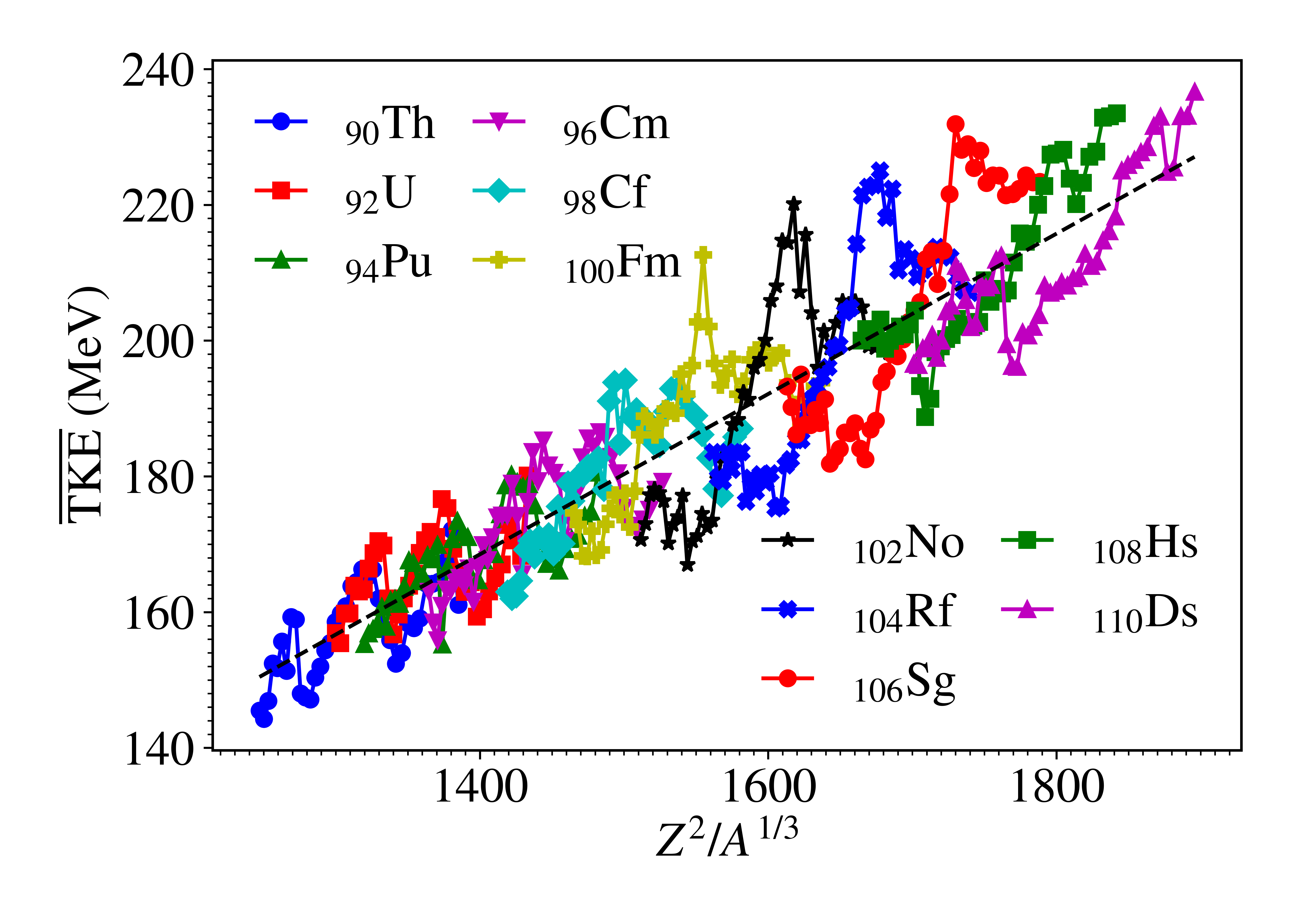}
\end{center}
\caption{\label{tke_fit} Mean TKE for even-even $90 \le Z \le 110$ nuclei as a function of the fissility parameter. The black dashed line represents the regression given by $\overline{\text{TKE}}=0.118 Z^2/A^{1/3}+3.15$.}
\end{figure}

\begin{figure*}[htbp]
\begin{center}
\includegraphics[width=\linewidth]{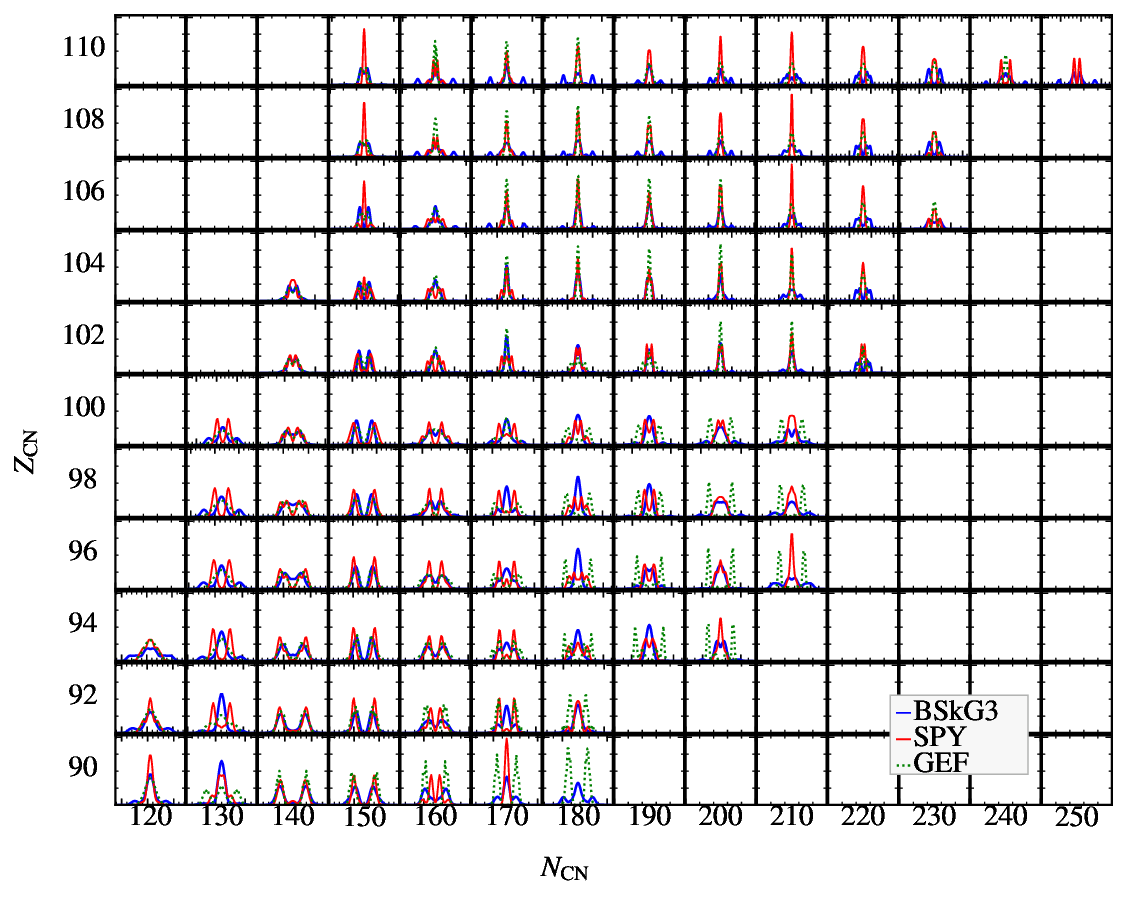}
\end{center}
\caption{\label{isotopic_chains_YA_BSkG3_SPY_GEF} Pre-neutron emission mass yields for selected even-even nuclei obtained with BSkG3+TDGCM (blue solid line), SPY (red solid line) and GEF (green dotted line).}
\label{isotopic_chains_YA_BSkG3_SPY}
\end{figure*}

In Fig. \ref{tke_fit}, we first extend the mean TKE analysis of the previous section. With the whole dataset taken into account, the least-squares linear regression yielded a coefficient of determination of $R^2=0.82$, with a a slope of $0.1181\pm0.0013$ and an intercept of $3.1540\pm 2.051$, compatible with the Viola formula. However, a difference in the intercept is expected: our scission configurations are weighted according to the FFDs at $E_{\mathrm{exc}}^{\mathrm{CN}} = 8$~MeV, whereas the Viola systematics was obtained from experimental data encompassing SF, neutron-induced fission, and heavy-ion-induced fission~\cite{Viola1963}. Differences in the excitation energy result in different fission mechanisms and scission configurations that modify the TKE while preserving the underlying fissility dependence. 

Although the Viola formula gives the global trend, deviations up to $\pm 20$~MeV found when considering nuclei away from the known actinides. More specifically, our results exhibit fluctuations along individual isotopic chains, which can be attributed to transitions between symmetric, asymmetric, and, in some cases, super-asymmetric fission modes. We observe that experimental outliers, such as $^{258}$Fm, are not isolated points but rather part of a relatively smooth evolution, in which one fission channel becomes energetically favored and eventually predominant due to the presence of lower barriers or deeper valleys on the PESs. 

Figure~\ref{isotopic_chains_YA_BSkG3_SPY} compares  our BSkG3+TDGCM predictions of the pre-neutron mass yields for a selection of nuclei in the region explored in this study with those obtained using the SPY model based on the microscopic BSk27 EDF inputs \cite{Lemaitre2019}. For reference, we also included the predictions of the GEF model (version 2019/1.2) \cite{Schmidt2016}. While the excitation energy considered in GEF might differ by a few MeV with ours, such a variation should only vary slightly the shape of the distributions, rather than the position of the main peaks. 

\begin{figure}[htbp]
\begin{center}
\includegraphics[width=\linewidth]{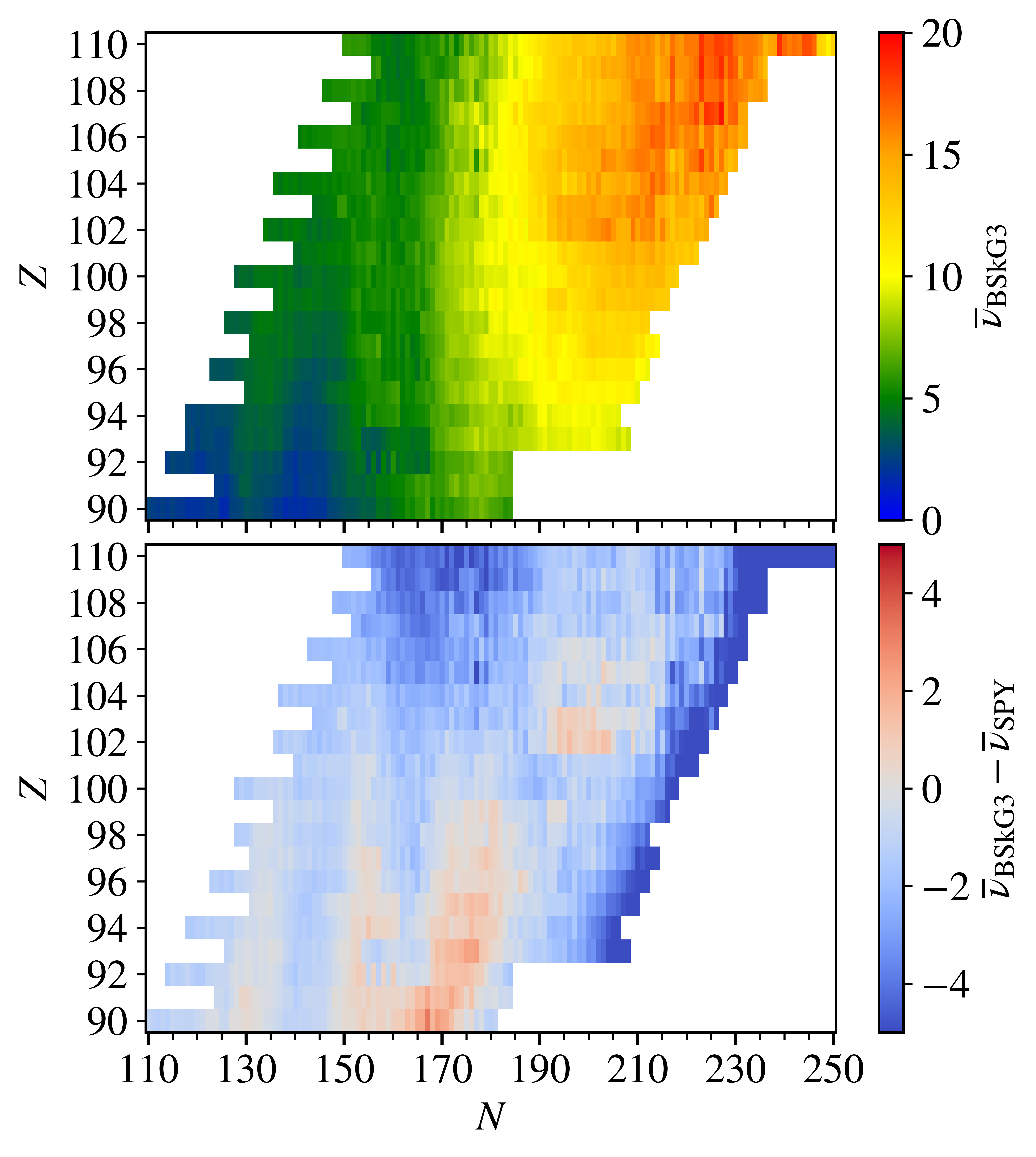}
\end{center}
\caption{\label{prompt_neutron_multiplicity_bskg3_spy}. (a) Prompt neutron multiplicities for all nuclei in the region Th-Ds obtain with BSkG3+TDGCM and (b) the difference with respect to the SPY model predictions \cite{Lemaitre2021}.
}
\end{figure}

The BSkG3+TDGCM and SPY mass yields show good agreement throughout the isotopic chains with neutron numbers between $N=140$ and $N=150$, extending up to $Z=108$. In the region of the actinides for which experimental data are available, both models provide a comparable description of the observed fission yields. Moreover, the level of qualitative agreement between the three models is reasonably good for nuclei between 120 and 160 neutrons. Noticeable differences emerge at larger proton or neutron numbers. In particular, the symmetric-fission peaks predicted by SPY and GEF are narrower than those obtained with BSkG3+TDGCM, most clearly for $Z>106$. These differences also affect the predicted prompt neutron multiplicities, as shown in Fig. \ref{prompt_neutron_multiplicity_bskg3_spy}. The broader symmetric-fission yields predicted by BSkG3+TDGCM lead to contributions from a larger number of fragment configurations with lower excitation energies, resulting in a reduced number of prompt neutrons emitted on average with respect to SPY predictions. 

A further distinctive feature of the BSkG3+TDGCM predictions is the emergence of strongly asymmetric fission modes for $Z>106$, characterized by the production of a fragment close to the doubly magic nucleus $^{208}\mathrm{Pb}$. In particular, these fission modes are observed in isotopes with an $N/Z$ ratio close to that of $^{208}\mathrm{Pb}$, $N/Z=126/82$. Moreover, in the heaviest isotopes of Ds, we also observe a fission mode involving the production of a $^{266}\mathrm{Pb}$ fragment, for which the corresponding $N/Z$ ratio is close to $184/82$, indicating the important role played by the neutron shell closure at $N=184$~\cite{Bonaiti2025}. These highly asymmetric fission modes also have a significant impact on the prompt neutron multiplicity, as both the Pb fragment and its lighter complementary fragment are produced with comparatively low excitation energies and therefore emit considerably fewer neutrons. This highly asymmetric fission mode, or alternatively the cluster emission, will be studied in more details in a forthcoming paper.

\section{Conclusions and future work}\label{conclu}

In this work, we have demonstrated the predictive power of the
BSkG3 model for describing FFDs when combined with the TDGCM
framework. In previous studies, we benchmarked our fission
predictions for fission barriers and SF half-lives, showing that
our results achieve the highest accuracy on known data among
large-scale EDF nuclear models. Here, we extend this analysis to
the description of fission yields and prompt neutron
multiplicities.

In contrast to more phenomenological approaches, the only
empirical adjustments introduced in this work are Gaussian
smoothing parameters and an even--odd correction, calibrated
against approximately ten neutron-induced
pre-neutron-emission yield datasets. Despite this minimal
calibration, the methodology reproduces both pre- and
post-neutron-emission yields, TKE and $\bar{\nu}(A)$ distributions, and the total neutron multiplicity per fission event, in good agreement with experimental data. Motivated by these results, we extended the calculations using the FELIX code and the microscopic inputs provided by the BSkG3 EDF to encompass all nuclei with $90\leq Z\leq 110$ lying between the proton and neutron drip lines.

Regarding our BSkG3+TDGCM approach to FFDs, there remains
significant room for improvement. We have first assumed that TKE
distributions can be described solely in terms of pure Coulomb
repulsion between the pre-fragments. While the arbitrariness in
the definition of scission provides some freedom in selecting
configurations that reproduce experimental data reasonably well,
there is no guarantee that this level of agreement will persist for
heavier nuclei. A more consistent treatment would require
estimating both the collective kinetic energy and the nuclear
interaction energy stored in the neck region, thereby reducing
the sensitivity to the choice of neck size.

A related limitation concerns the vicinity of the scission
frontier, where the collective energy surface is affected by the
discontinuities associated with neck rupture. The introduction of
an explicit neck constraint in the approach to scission would
reduce the fluctuations in particle number associated with the
partitioning of the nucleons contained in the neck between the
emerging fragments, while providing a more robust definition of
the frontier of the simulation domain. More generally, the
variational construction of continuous PESs recently proposed
in~\cite{Carpentier24} offers a conceptually appealing path
towards smooth, discontinuity-free surfaces connecting the pre-
and post-scission regions, although its application to the more
than one thousand PESs considered here remains well beyond present
computational capabilities.

The odd-even staggering in the fragment charge distributions is
currently described by a purely phenomenological correction. A
microscopic treatment would require particle-number projection
applied to the scission configurations, restoring definite integer
proton and neutron numbers to the fragments and capturing the
odd-even structure at its origin. However, as noted in
Sect.~\ref{theor}, such beyond-mean-field techniques remain
computationally prohibitive at the scale of the present dataset.

Another degree of freedom worth investigating is triaxiality,
which can effectively reduce barrier heights by up to a few MeV.
While recent works have suggested that triaxial deformation has a
limited impact on mass and charge yields~\cite{Regnier2016b},
there are cases in which energy differences of this magnitude may
allow the wave packet to access different fission-mode valleys.
Indeed, as illustrated in Fig.~\ref{Th202_yield_pes}, the mass
yields change significantly when the excitation energy is
increased by a few MeV. In the case of neutron-induced fission
initiated near or above the primary barrier, triaxiality is
therefore expected to have a minor effect on the final
observables. In our SF framework, however, where the wave packet
tunnels through the barrier, energy differences of a few MeV can
have a noticeable impact on the resulting dynamics by allowing,
or preventing, access to different valleys of the fission PES.

Finally, full consistency of the nuclear ingredients is not yet
achieved. While all quantities in this work were derived within
EDF-based frameworks, the nuclear level densities used to
determine the excitation energy of the fission fragments were
taken from the BSk27 model. Generating a dedicated set of level
densities, evaluated at the quadrupole and octupole deformations
extracted from our scission configurations, is desirable, but
represents a substantial computational investment that was
beyond the scope of the present work. In addition, the neutron
separation energies were taken from the BSkG3 mass table and
therefore do not explicitly account for the deformation of the
fragments at scission. Improving the description of both
ingredients is expected to refine the predicted prompt neutron
multiplicities and, through them, the post-neutron-emission FFDs.


\section*{Acknowledgments}
The authors are grateful to J.-F. Lema\^\i tre for insightful discussions and for sharing data.
This work was supported by the Fonds de la Recherche Scientifique (F.R.S.-FNRS) and the Fonds Wetenschappelijk Onderzoek--Vlaanderen (FWO) under the EOS Projects No.~O000422 and O022818F, as well as by the F.R.S.-FNRS under the MIS Project No.~40028446. This research benefited from computational resources made available on the Tier-1 supercomputer Lucia of the Fédération Wallonie--Bruxelles, infrastructure funded by the Walloon Region under Grant Agreement No.~1117545. Additional computational resources were provided by the Consortium des Équipements de Calcul Intensif (CÉCI), funded by F.R.S.-FNRS under Grant No.~2.5020.11 and by the Walloon Region. We acknowledge the EuroHPC Joint Undertaking for awarding access to the MareNostrum5 supercomputer at the Barcelona Supercomputing Center (BSC), Spain, under projects EHPC-DEV-2025D04-097 and EHPC-DEV-2026D01-043. We further acknowledge EPICURE, a EuroHPC Joint Undertaking initiative, for supporting our work on MareNostrum5 in the context of these development projects.

\bibliography{apssamp}

\end{document}